\documentclass[12pt]{article}
\usepackage{latexsym}
\usepackage{amsmath}
\usepackage{amsfonts}
\usepackage{amssymb}
\usepackage{amsthm}
\usepackage{fullpage}
\usepackage{setspace}
\usepackage{graphicx}
\usepackage{tikz}
\usetikzlibrary{arrows}
\usepackage{hyperref}
 \hypersetup{
    colorlinks   = true,
     citecolor    = blue,
     linkcolor=blue,
     urlcolor=blue
}
\usepackage{natbib}
\usepackage{bm}

\newcommand\beq{\begin{equation}}
\newcommand\eeq{\end{equation}}
\newcommand\bit{\begin{itemize}}
\newcommand\eit{\end{itemize}}
\newcommand\bea{\begin{eqnarray}}
\newcommand\eea{\end{eqnarray}}
\newcommand\beas{\begin{eqnarray*}}
\newcommand\eeas{\end{eqnarray*}}
\newcommand\beqa{\begin{eqnarray}}
\newcommand\eeqa{\end{eqnarray}}

\newtheorem{proposition}{Proposition}
\newtheorem{corollary}{Corollary}

\theoremstyle{remark}
\newtheorem{example}{Example}

\begin{document}

\title{Stability in Matching with Negative Externalities \\ via Leximin}
\author{Grigorii Siialov \quad Alex Suzdaltsev\footnote{Siialov: HSE University, Saint Petersburg (e-mail: 
grisiol294@gmail.com), Suzdaltsev: HSE University, Saint Petersburg (e-mail: asuzdaltsev@gmail.com).
We thank Alexander Nesterov and Arseniy Samsonov for valuable comments. 
Support from the Basic Research Program of HSE University is gratefully acknowledged (HSE-BR-2025-077).}}

\maketitle

\begin{abstract}
We establish the existence of a pairwise stable matching admitting no justified envy in two classes of many-to-one matching problems with negative externalities (peer effects). In these settings, the negative externalities arise from competition for scarce resources at an institution, and known approaches to establishing the existence of a pairwise stable matching are not applicable. Instead, for our proofs we adapt a leximin technique from the literature on congestion games. Beyond existence, this approach also yields an automatic proof that in one of our settings, a stable matching can be reached from any matching by a sequence of blocks.

\vspace{2em}


\end{abstract}

\newpage
\section{Introduction}\label{sec: intro}
Many matching problems involve \emph{peer effects}, i.e., the dependence of an agent's utility not only on her match but also on the set of other agents with whom she shares her match. Thus, students may care about the set of their classmates at a given school, while workers 
may care about who their colleagues are. It is well-known that such many-to-one matching problems \emph{with preferences over colleagues} do not admit a stable matching in general \citep{dutta1997stability, echenique2007solution} and require a separate analysis. 

A special type of peer effects that has only recently gained attention in the matching literature \citep{phan2024crowding, copland2023school} is \emph{negative} peer effects that arise from competition for scarce resources at an institution. High schools may become quite literally congested, and PhD students do compete for faculty time and placement efforts, so one's relative rank within an institution matters. This rank clearly depends on the set of admitted students, so the admission of a stronger student can actually inflict a negative externality on the weaker ones. The famous ``ponds dilemma'' arises: when choosing a school, a student may have to decide whether she prefers to be a ``small fish in a big pond'' or a ``big fish in a small pond''.\footnote{A similar dilemma may occur in a labor market when workers compete for bonuses within firms that use relative performance evaluation.}  

Under which conditions does a stable matching exist in such situations? 
To address this question, we note that strategic interactions involving congestion have been extensively studied for more than 50 years in another literature, the one on \emph{congestion games}. A congestion game is a non-cooperative game where each player chooses one or several resources, and the payoff of a player depends negatively on the number (or the total weight) of players who chose the same resource. Road traffic games (where drivers choose routes) and job balancing games (where jobs choose machines) fall into this class, among many others. Much like a stable matching in matching literature, a key object of interest in the congestion games literature is a pure-strategy Nash equilibrium, and a number of techniques for establishing its existence have been developed. 
(We describe key contributions in this literature in section~\ref{literature}.)

Recently, \cite{gusev2024existence} considered a congestion game corresponding to the ponds dilemma that we described above.\footnote{Also, \cite{BILO202397} independently considered a similar game with a different interpretation.} One of the proposed interpretations of their model was exactly the one with PhD students competing for scarce faculty input. \cite{gusev2024existence} showed the existence of a pure-strategy equilibrium in several variants of this game. 
However, that model assumed, in line with the congestion games literature, that each school has a large, non-binding capacity and therefore admits any student applying to it. As a result, schools' preferences did not play a role in \cite{gusev2024existence}.

In this paper, we study a similar problem from a matching standpoint, and so introduce potentially binding school capacities into the ponds dilemma game. Importantly, if a school is at capacity, a student cannot freely join it, unless he is preferred by the school to some existing student. Thus, we endow the resources with preferences and introduce a cooperative element into the congestion game. 

More precisely, we study two settings: one with \emph{weight-based} resource allocation and the other with \emph{rank-based} resource allocation.  In the first setting, a student is endowed with a certain \emph{weight}, which stands roughly for her merit, and then every school's resource is allocated among its students in proportion to these weights. This setting differs from the congestion game in \cite{gusev2024existence} only in the fact that school capacities may be binding, and so schools' preferences start to play a role, as we described above. In the second, perhaps more realistic setting, there are no weights, and the resources are allocated by a rule that depends on a student's relative \emph{rank} in her class. The ranking reflects a school's preferences. While we again allow the school's capacities to be binding, in the special case where the capacities are large, this yields a congestion game of a novel type, which, to the best of our knowledge, has not been previously analyzed. 

In both settings, we establish the existence of a pairwise stable matching. We also provide some generalizations to ordinal preferences, establishing the existence beyond pure resource division. It is important to note that
in our settings, a pairwise stable matching may fail to be in the core and a core matching may fail to be pairwise stable.  The latter is because for a pairwise block, only one deviating student and her new school must become better-off; the approval of all other students remaining at this school is not required.\footnote{This is unlike pairwise stability as defined in Appendix A of \cite{echenique2007solution}.} Thus, it is entirely possible that these students will become worse-off after a block due to the negative externality, which is not allowed under core stability. Below, we give a simple example of a core matching which is not pairwise stable (and vice versa). This implies that the previous key results on core stability in matching with preferences over colleagues \citep{echenique2007solution, pycia2012stability} are not directly applicable to finding a pairwise stable matching in our settings.

At the same time, our environments are special cases of the general framework of matching with externalities in \cite{pycia2021matching}, and our pairwise stability is equivalent to theirs (under suitably defined choice functions). However, as we show in the Appendix~\ref{app: no me}, a key sufficient condition for existence from \cite{pycia2021matching}---the monotone externalities---does not hold in our models. In spite of this, a pairwise stable matching exists, and we establish this using a very different method.

This method originates from the aforementioned congestion games literature. One may show that in a class of congestion games---the ones where all players who chose the same resource get the same utility (perhaps after some individual monotone transformations)---the vector of all players' utilities grows \emph{in leximin order}\footnote{Informally, a vector $\bm X$ dominates $\bm Y$ in the leximin order if the smallest element of $\bm X$ is larger than that of $\bm Y$ or if the smallest elements are equal, but the second smallest element of $\bm X$ is larger than that of $\bm Y$, and so on.} after each profitable deviation.\footnote{The earliest mentioning of this observation appears to be in \cite{fotakis2002structure} who attribute it to Kurt Mehlhorn.} If follows that in such games, a pure-strategy Nash equilibrium must exist: namely, the strategy profile maximizing the vector of utilities in the leximin order must be one. Moreover, such games exhibit \emph{the finite-improvement property}---any sequence of profitable deviations must at some point stop---and admit a generalized ordinal potential, a function of strategy profile that grows after any profitable deviation (any function representing the leximin order will be one). 

In a matching environment, we have blocks instead of individual profitable deviations; upon a block, a (non-blocking) student may be released from a school involuntarily, and her welfare may drop sharply. As a result, 
after one has converted a congestion game into a matching problem, it is no longer true that the vector of all students' utilities will grow in leximin order after every block. Thus, it is far from obvious that the leximin technique can be extended even to the matching problems ``closest'' to the congestion games, like the one with weight-based resource allocation in this paper. 

Under weight-based resource allocation, we overcome the difficulty with the released students by noting that the leximin ordering can be restored if, immediately after the block in which student $i$ replaces student $j$ at a school, one puts the released student $j$ into the school from which $i$ has come. Such a \emph{block-associated swap} does in no way follow from the definition of a block; it is a purely algorithmic move that we perform to eventually construct a stable matching. Namely, we build a simple algorithm that performs either blocks themselves or block-associated swaps, depending on whether $i$ takes a vacant seat or displaces student $j$ upon a block; we establish that the vector of (normalized) student utilities grows in the leximin order at each step, which implies that the algorithm terminates and the terminal matching is stable (Proposition~\ref{leximin}). Because every block-associated swap may be represented as two consecutive blocks, this algorithm also constructs a \emph{path to stability} \citep{roth1990random} in this setting: one can connect any matching to a stable one by a sequence of blocks.  

All of the above applies also to the ordinal generalization of the weight-based setting that we provide in Proposition~\ref{theorem}. Interestingly, even though the pairwise stability that we study is independent from core stability in our environments, a key condition for core stability from \cite{pycia2012stability}---pairwise alignment of preferences---partially reemerges. Namely, our sufficient conditions for the existence of a stable matching in Proposition~\ref{theorem} involve pairwise alignment of \emph{students'
} preferences. At the same time, the profile of \emph{all agents'}---students' and schools'---preferences is \emph{not} pairwise aligned in our settings.

In our second setting of \emph{rank-based} resource allocation, even the profile of students' preferences is not necessarily pairwise aligned. Nevertheless, we show that a \emph{certain} matching that maximizes the vector of utilities in the leximin order must be stable (Proposition~\ref{rank-based}). The technique here is substantially different from the weight-based case and does not exploit the block-associated swaps. First, we restrict attention to \emph{candidate matchings} that are generated by applying the deferred acceptance algorithm to every subproblem in which the number of students at every school is fixed. Then, we show that the leximin-best candidate matching must be stable. (This matching will be leximin-optimal both among candidate matchings and globally.) 
This result can also be generalized to a broader class of ordinal preferences (Proposition~\ref{rank_gen}).

Recently, \cite{romm2024stability} have pointed out that stability and lack of justified envy are logically independent in general. This is also the case in our setting, due to the externalities. However, in both settings we show that the leximin-optimal matchings we identify are \emph{simultaneously} stable and eliminating justified envy. Thus, a stable matching admitting no justified envy exists (Corollaries~\ref{no envy}, \ref{no envy 2}). There may also exist stable matchings not eliminating justified envy, see section \ref{sec: weighted}. 

After the positive results, in section~\ref{sec: counterexample} we provide an example where no stable matching exists. This example features weight-based resource allocation, but the students' weights are school-specific. As a result, the students' preference profile is neither pairwise aligned nor aligned in the sense of Proposition~\ref{rank_gen}. One may also interpret the instability in this example as stemming from the resource allocation rule being ``too sensitive'' to the situation. Namely, in the weight-based setting of section~\ref{sec: weighted} the resource allocation rule does depend strongly on individual (her weight) but does not depend on school, and we get stability. In the rank-based setting of section~\ref{sec:rank}, the resource allocation rule can depend on school but cannot depend strongly on individual---it can depend only on her relative rank which is a coarser measure of ability than the absolute weight; in this setting, we get stability again. However, when the resource allocation rule depends both on school and strongly on individual (as in the case where the resource allocation is weight-based and weights are school-specific), stability may be lost.

\subsection{Relation to literature}\label{literature}
This paper bridges two literatures: one on matching with externalities and the other on congestion games.

\textbf{Matching with externalities.}
Externalities in matching arise when an agent's preferences depend not only on her match but also on how other agents are matched to each other. In the limit, an agent may care about the whole matching.
\cite{sasaki1996two} first demonstrated that in general, a pairwise stable matching does not exist if externalities are present. 
However, a stable matching exists under various restrictions on preferences and types of externalities 
\citep{hafalir2008stability, mumcu2010stable, bando2012many,  pycia2021matching}. \cite{pycia2021matching} introduced one of the most general such conditions, monotone externalities, that, in conjunction with standard substitutability, 
ensures the existence of a stable matching. In Appendix~\ref{app: no me}, we show that the monotone externalities condition does not hold in our environments.

A special type of externality (studied here) arises under peer effects, whereby an agent cares about the set of other agents with whom she shares a match. This is known as the model with ``preferences over colleagues". \cite{dutta1997stability} showed that the core in such a model may be empty;  \cite{dutta1997stability}, \cite{ma2001job} and \cite{revilla2007many} provided positive results for certain special cases. \cite{echenique2007solution} give an algorithm that finds all core matchings for an arbitrary problem (or declares that the core is empty).
In a more general setting, \cite{pycia2012stability} showed that the pairwise alignment of agents' preferences over coalitions is a sufficient and, in some sense, necessary condition for the existence of a core coalition structure. As we noted above, all these results are not directly applicable in the present paper as core matchings may fail to be pairwise stable in our settings.

The two papers closest to ours are 
\cite{phan2024crowding} and \cite{copland2023school}. 
Both papers are devoted specifically to negative peer effects in school choice. In \cite{phan2024crowding}, a school's resource is divided equally among students who have preferences over resource-school pairs. \cite{phan2024crowding} establish the existence of a Rationing Crowding equilibrium, a concept that eliminates justified envy when students take all resource ratios as given. Thus, the concept is Walrasian in spirit. 
(\cite{bogomolnaia2025fair} study a related concept of \emph{competitive assignment} in an environment where the ``schools'' are just ``posts" that do not have priorities over students, and so there is no notion of justified or unjustified envy; a competitive assignment requires elimination of all envy, but it does not always exist.)  

\cite{copland2023school} considers an environment where students' preferences over coalitions depend only on school and class size.
Using a version of the deferred acceptance algorithm allowing voluntary withdrawals, he establishes the existence of a stable matching under exactly the same concept of stability as in the present paper. A major difference of our model from both \cite{copland2023school} and \cite{phan2024crowding} is that we study richer preferences over colleagues, induced by non-uniform resource allocation (but our model does not subsume \cite{copland2023school} or \cite{phan2024crowding} as a special case). In Appendix~\ref{app: copland}, we show that Copland's algorithm may fail to find a stable matching once a student's preferences over colleagues are not pinned down by class size alone. 

Other papers that study stability under peer effects include
\cite{bykhovskaya2020stability}, \cite{leshno2021stable}, \cite{cox2023peer}. \cite{bykhovskaya2020stability} focuses on positive externalities, while \cite{leshno2021stable} and \cite{cox2023peer} study models with a continuum of students which ensures the existence of a stable matching under mild assumptions.

All of the above papers have extensively studied the existence of a stable matching under various types of externalities. However, the problem of \emph{paths to stability} \citep{roth1990random}---the question of whether one can connect any matching to a stable via a sequence of blocks---has not been explored (to the best of our knowledge) under preferences over colleagues beyond markets with couples \citep{klaus2007paths}. In the present paper, a path to stability is built automatically as a by-product of the existence proof.

\textbf{Congestion and potential games.}
In a seminal paper, \cite{rosenthal1973class} introduced congestion games and established the existence of a pure-strategy Nash equilibrium using a (now classic) potential function approach. A general theory of potential games was then developed in another seminal paper, \cite{monderer1996potential}. In particular, \cite{monderer1996potential} showed that any finite game admitting an exact potential is isomorphic to some congestion game.\footnote{It is notable that Lloyd Shapley made seminal contributions to both matching \citep{gale1962college} and congestion games \citep{monderer1996potential}, the two literatures that we attempt to bridge here.} 
\cite{milchtaich1996congestion} showed that a pure-strategy Nash equilibrium exists in unweighted congestion games with player-specific payoff functions, even though such games do not always admit a potential.\footnote{\label{foot: copland milchtaich}
It appears that \cite{copland2023school}'s proof of existence of a stable matching contains a rediscovered \cite{milchtaich1996congestion}'s proof of existence of a pure NE. Indeed, general students' preferences over (school, class size) pairs in \cite{copland2023school} correspond to player-specific payoff functions in an unweighted congestion game. Adding students one-by-one in \cite{copland2023school} corresponds to the inductive proof in \cite{milchtaich1996congestion}. Lemma 3 in \cite{copland2023school} is analogous to the Lemma, part (a) in \cite{milchtaich1996congestion}: both lemmas show in a similar way that after adding a student, the ensuing chain reaction of moves will terminate. 
However, \cite{copland2023school}'s proof does indeed contain substantial novelty relative to \cite{milchtaich1996congestion}, because, like we, \cite{copland2023school} considers a matching environment and thus has to deal with schools' preferences and involuntarily released students.
}

The leximin approach to establishing equilibrium existence in (possibly weighted) congestion games has been pioneered by \cite{fotakis2002structure} (who attribute the idea to Kurt Mehlhorn) and 
\cite{even2003convergence}, and further developed by \cite{fabrikant2004complexity}, \cite{andelman2009strong}, \cite{harks2013strong}. As such, the leximin order allows to establish the finite improvement property in relevant games, and thus provides a special way of constructing a (generalized ordinal) potential function.

\cite{milchtaich2009weighted} provides a survey of congestion games with separable preferences, the class of games closest to our model in section~\ref{sec: weighted}. As we noted above, one of such games---the one studied by \cite{gusev2024existence} and  \cite{BILO202397}---serves directly as the basis of the weight-based resource allocation setting in our paper. Unlike \cite{gusev2024existence} and \cite{BILO202397}, we impose potentially binding schools' capacities and study the existence of a stable matching.

\textbf{Other related literature.}
The recent paper \cite{bogomolnaia2025fair}, mentioned above, studies \emph{fair} assignment of agents to congested facilities (which do not have preferences over agents) and shows that it is always possible to ensure that every agent gets one of her top-($1/\#\mbox{facilities}$) outcomes. \cite{bogomolnaia2025fair} also establish the properties of competitive  assignment, an equilibrium concept related to that of \cite{phan2024crowding}, and show that a suitably defined fractional competitive assignment exists and is essentially unique. \cite{bogomolnaia2025fair} do not use the leximin ordering.
However, more generally in social choice, maximizing the vector of agents' utilities in leximin ordering is a standard refinement of the egalitarian solution. \cite{bogomolnaia2004random} and \cite{kurokawa2018leximin} show that (in a setting without congestion) the corresponding leximin mechanism has many attractive properties beyond fairness.

In another recent paper, \cite{demuynck2024potentials} extend the notion of a potential function to cooperative environments, thus bridging several literatures (e.g., they show the paths-to-stability result of \cite{roth1990random} may be seen as stemming from the existence of a weak better reply potential in matching problems). Our paper is similar to \cite{demuynck2024potentials} in its ``bridging'' spirit, and concerns matching with externalities, which was not discussed in \cite{demuynck2024potentials}. 

\subsection{The structure of the paper}
Our paper is organized as follows. In section~\ref{sec: preliminaries} we lay out the general framework. In section~\ref{sec: weighted} we consider the setting of weight-based resource allocation and in subsection~\ref{generalization} its generalization. In section~\ref{sec:rank} we consider the setting of rank-based resource allocation and in subsection~\ref{sec: rank-gen} its generalization. In section~\ref{sec: counterexample} we provide a related example without a stable matching and discuss reasons for non-existence. Section~\ref{sec: conclusion} concludes. In Appendix~\ref{Appendix}, we illustrate the construction in Proposition~\ref{rank-based} in an example, show that the monotone externalities condition does not hold and also provide examples showing that some alternative approaches for establishing existence may fail in our environment.

\section{Preliminaries}\label{sec: preliminaries}
In this section, we provide common definitions for the two settings that we study in sections~\ref{sec: weighted} and \ref{sec:rank}.
Let $S$ be a finite non-empty set of schools and $I$ be a finite non-empty set of students. These names are for concreteness, and other interpretations are possible. The capacity of school $s$ is $q_s\in\{1,2,\ldots\}$. Each school $s$ has a strict, complete and transitive preference relation $\succ_s$ over the set of students, with all students being acceptable to every school.\footnote{The preferences of school $s$ over sets of students are responsive to $\succ_s$, but, as we will see momentarily, under our pairwise stability concept, a school never has to compare two sets of students that differ more than by one student.}
At the same time, a student may care not only about which school she is at but also about the set of her colleagues there; these are the externalities in our setting. Thus, each student $i$ has a (potentially non-strict) complete and transitive preference relation $\succeq_i$ over $S\times 2^I_i\cup\{(i,i)\}$, where $2^I_i$ is the set of subsets of $I$ that contain $i$, and $(i,i)$ denotes the possibility of not being assigned to any school ($i$'s outside option). We allow indifferences in students' preferences, since some indifferences over colleagues are inherently present in our second setting, the one of rank-based resource allocation. Let $\succ_i$ be the strict (asymmetric) part of $\succeq_i$. 

A \textbf{matching} $\mu$ is a mapping from $I$ to $S\cup I$ such that if $\mu(i)\notin S$ then $\mu(i)=i$, and for all $s\in S$, $|\mu^{-1}(s)|\le q_s$. With this notation, if $\mu(i)\in S$ then $\mu^{-1}(\mu(i))$ is the set of students at a school that $i$ is at, and $(\mu(i),\mu^{-1}(\mu(i)))$ is the coalition that $i$ is part of under $\mu$.\footnote{Note that when $i$ is unmatched, $(\mu(i),\mu^{-1}(\mu(i)))=(i,i)$. This is the reason for using the notation $(i,i)$ for $i$'s outside option.}

A pair $(i,s)$, where $i\in I$, $s\in S$, is a \textbf{blocking pair} of $\mu$ iff $s\neq \mu(i)$ and:
\begin{enumerate}
    \item If $|\mu^{-1}(s)|<q_s$, $(s,\mu^{-1}(s)\cup\{i\})\succ_i (\mu(i),\mu^{-1}(\mu(i)))$;
    \item If $|\mu^{-1}(s)|=q_s$, $\exists j\in \mu^{-1}(s)$ such that $i\succ_s j$ and $(s,\mu^{-1}(s)\cup\{i\}\setminus\{j\})\succ_i (\mu(i),\mu^{-1}(\mu(i)))$.
\end{enumerate}

In words, the pair $(i,s)$ blocks matching $\mu$ if either (1) there exists a vacant seat at $s$ and $i$ would rather take it than remain at $\mu(i)$ or (2) the school $s$ is at capacity, but if it replaces some current student $j$ with $i$, both the school and the student $i$ will be strictly better-off. 

A matching $\mu$ is \textbf{individually rational} if $(\mu(i),\mu^{-1}(\mu(i)))\succeq_i (i,i)$ for all $i\in I$. A matching $\mu$ is \textbf{pairwise stable} or simply \textbf{stable} if it is individually rational and admits no blocking pairs.

Our pairwise stability concept is the same as in  \cite{bykhovskaya2020stability}, \cite{leshno2021stable}, \cite{cox2023peer}, \cite{copland2023school} (it is called ``extended elimination of justified envy'' in \cite{copland2023school}). This stability concept is different from pairwise stability under externalities as defined in Appendix A of \cite{echenique2007solution}. This is because under our stability concept, we do not require that \emph{all} agents at a new coalition formed after a block become weakly better-off as a result of it. Indeed, under negative externalities, previously enrolled students staying at the blocking school will become worse-off after the block. For the same reason
our pairwise stability is \emph{not} implied by the core stability \citep{echenique2007solution, pycia2012stability}, which is a somewhat non-standard feature of our environment.\footnote{In \cite{bykhovskaya2020stability}, the pairwise stability defined above \emph{is} implied by the core stability because she considers a setting with positive externalities only. 
} 
Example~\ref{example 2} in section~\ref{sec: weighted} features a pairwise unstable matching being present in the core defined by weak domination $C_W$.\footnote{In the classical setting without externalities, the core $C_W$ coincides with the pairwise stable set $S$ \citep{roth1990two}. In our paper, in general $C_W\not\subseteq S$ and $S\not\subseteq C_W$, see Examples~\ref{example 1}, \ref{example 2} and footnote~\ref{stable_not_core} below.
}

\cite{romm2024stability} emphasize differences between stability and no justified envy in matching, showing that in general these two notions are logically independent. 
In our settings, they are also different, due to the externalities. We say that \textbf{$i$ has justified envy towards $j$} under matching $\mu$ if $\mu(j)=s\in S$, $\mu(i)\neq s$, $i\succ_s j$ and $(s,\mu^{-1}(s)\cup\{i\}\setminus\{j\})\succ_i (\mu(i),\mu^{-1}(\mu(i)))$. In words, $i$ wants to take $j$'s seat at school $s$ while being preferred by school $s$ to $j$. This is effectively part 2 of the definition of a blocking pair above but without the requirement that the school $s$ is at capacity. A matching $\mu$ \textbf{admits no justified envy} if no student $i$ has justified envy towards any other student at $\mu$. Below, we give examples of stable matchings admitting justified envy and unstable matchings admitting no justified envy. However, we establish that in our settings, there always exists at least one stable matching admitting no justified envy.  

Finally, we define the \textbf{leximin order}. For a vector $\bm X\in \mathbb{R}^n$, let $\bm X^{\uparrow}$ be $\bm X$ sorted in ascending order and let $\bm X_k^{\uparrow}$ be its $k$th coordinate. Then, a vector $\bm X$ dominates another vector $\bm Y$ in leximin order, written $\bm X\succ^{leximin}\bm Y$, if there exists an index $k\in\{1,\ldots,n\}$ such that $\bm X^{\uparrow}_{k}>\bm Y_{k}^{\uparrow}$ and, if $k>1$, $\bm X_j^{\uparrow}=\bm Y_j^{\uparrow}$ for all $j<k$. If $\bm X$ is a permutation of $\bm Y$, we have  $\bm X\sim^{leximin}\bm Y$. Clearly, the relation 
$\succ^{leximin}$ is transitive, and for any two vectors $\bm X$ and $\bm Y$, exactly one of the following three statements holds: $\bm X\succ^{leximin}\bm Y$, $\bm Y\succ^{leximin}\bm X$, $\bm X\sim^{leximin}\bm Y$.

\section{Weight-based resource allocation}\label{sec: weighted}
In this section, we first provide the existence result for the setting of \emph{weight-based resource allocation} (Proposition~\ref{leximin}), and then give its generalization to ordinal preferences (Proposition~\ref{theorem}). Even though Proposition~\ref{theorem} is more general than Proposition~\ref{leximin}, we find it instructive to first formulate and prove Proposition~\ref{leximin} in order to better elucidate the connection to the congestion games literature. 

The weight-based setting is the same as the setting with school-independent weights in \cite{gusev2024existence} modulo the fact that now schools may have binding capacities.  
We endow school $s$ with a resource of size $R_s>0$, and student $i$ with a weight of $w_i>0$, which reflects her strength (merit). Then, the utility of a student $i$ at the school $\mu(i)=s$ is equal to 
\begin{equation}\label{resource_rule}
u_{is}=R_s\frac{w_{i}}{\sum\limits_{j\in \mu^{-1}(s)}w_{j}},  
\end{equation}
that is, the resource is allocated in proportion to students' weights. The students' preferences $\succeq_i$ are defined by \eqref{resource_rule}, with the utility of being unassigned being always equal to 0. Any school prefers a stronger student to a weaker one, so $i\succ_s j$ iff $w_i>w_j$. For simplicity, here we assume that all the weights are distinct.\footnote{Our more general Proposition~\ref{theorem} also covers the case of possibly non-distinct weights, see footnote~\ref{foot: non-distinct}.}

When all schools' capacities are large (non-binding), only part 1 of the definition of a blocking pair applies, and a pairwise stable matching is equivalent to a Nash equilibrium in a game where students are free to choose schools, studied in \cite{gusev2024existence}. Theorem 1 in \cite{gusev2024existence} establishes, by means of a greedy algorithm, that in this case a stable matching exists. In Appendix~\ref{Appendix}, we show that when schools have binding capacities, the greedy algorithm from \cite{gusev2024existence}, as well as the algorithm from \cite{copland2023school}, may not produce a stable matching, so a different proof method is needed.

A key idea of our paper is that such a proof method can be based on the leximin ordering, exploited in the congestion games literature. There, capacities are non-binding, and the argument works as follows. First, the argument applies to situations where all players who choose a particular strategy (school) get the same utility. This can be readily achieved here by considering normalized utilities $u_{is}/w_i$; this does not change the students' preferences $\succeq_i$. 
Then, consider a matching $\mu$ which is blocked by $(i,s)$ so $i$ wants to occupy a vacant seat at school $s$. After this block is realized, all the students who become worse-off as a result are the students at $s$. However, their new normalized utilities are equal to that of $i$, which has actually increased. This implies that after the block the vector of all students' normalized utilities $\bm V\in \mathbb{R}^{|I|}$ must increase in the leximin order, as no normalized utility decreases to a level smaller than the level some other utility has increased to. 
It follows that the matching (strategy profile) that maximizes the vector of normalized utilities in the leximin order may not admit any blocking pair (profitable deviation), as it cannot grow in leximin order any further; thus, it is stable (a Nash equilibrium). This is the argument discovered by \cite{fotakis2002structure} and \cite{even2003convergence}, and described in \cite{milchtaich2009weighted}.

It is not immediate whether and how this argument can be adapted to the case of binding capacities. A challenge is that if the capacity is binding, then after a block $(i,s)$ is realized, some other student $j$ is released from $s$ and his utility becomes lower than it used to be, while not being equal to $i$'s utility, so the leximin argument fails. To overcome this, we prove below that, fortunately, the leximin dominance can be restored if immediately after the first block is realized and $j$ is released, we send $j$ to the vacant seat that was created at $i$'s original school after he left it. Thus, as an algorithmic decision, we perform a \textbf{block-associated swap}: send $i$ to $s$ and, after that, send the released student $j$ to $\mu(i)$, a school where $i$ was. In fact, this swap is a sequence of two blocks: $(i,s)$ and then $(j,\mu(i))$, as $j$ prefers $\mu(i)$ to the no-school option $(j,j)$ that he receives due to being released from $s$.

Now we are ready to state and prove our first result. 
\begin{proposition}\label{leximin}
In the setting of weight-based resource allocation, described above, a stable matching exists. Moreover, a stable matching can be reached from any matching by a sequence of blocks.

\end{proposition} 

\begin{proof}
For any matching $\mu$, define the vector of normalized utilities $\bm V(\mu)\in \mathbb{R}^{|I|}$ by $V_i(\mu):=u_{i\mu(i)}/w_i$.  

Consider the following simple \textbf{algorithm}. 

\textbf{Preparatory stage.} Start with an arbitrary matching $\mu_0$. If there are both unassigned students and vacant seats, perform the blocks of unassigned students with schools having vacant seats (arbitrarily). If after that there are still unassigned students (and thus no vacant seats), and some of those unassigned students are ranked higher than some assigned ones, perform blocks where the higher-ranked students replace the lower-ranked ones (arbitrarily). After this, all the unassigned students (if any) are the lowest-ranked ones, and there is no blocking pair involving an unassigned student. Proceed to the Main stage.

\textbf{Main stage}. Now, if at the current matching $\mu$ there is a blocking pair $(i,s)$, perform this block if $|\mu^{-1}(s)|<q_s$ and perform the block-associated swap if $|\mu^{-1}(s)|=q_s$. If the resulting matching is not stable, repeat (taking any blocking pair). Note that during this process, no assigned student will become unassigned.

We shall show that $\bm V(\mu)$ strictly grows in leximin order with each iteration within the Main Stage. Because the set of matchings is finite, $\bm V(\mu)$ cannot grow indefinitely. Thus, at some point the process must terminate, which means that it has found a matching $\mu^*$ admitting no blocking pairs, i.e., a stable one.  (Alternatively, this implies that any matching that globally maximizes $\bm V(\mu)$ in the leximin order must be stable, as we discussed above.)

This construction also proves the second assertion of the proposition because any block-associated swap is a sequence of two blocks (as discussed above). Thus, the path created by the algorithm can be seen as a sequence of blocks connecting $\mu_0$ to $\mu^*$ that was desired.

The case where the blocking school is under capacity is already covered by the classical argument from congestion games. At the end of this proof, we will show how to recover it from the argument below.

So suppose the blocking school is at capacity, and we perform a block-associated swap,  
changing the matching from $\mu_1$ to $\mu_2$.
Suppose $(i,s_2)$ is a blocking pair and $i$ is swapped with $j$ where $i\succ_{s_2} j$. Let $s_1=\mu_1(i)$ be $i$'s initial school; $j$ went there after the swap.

Let $v:=V_i(\mu_1)$ be the initial level of $i$'s normalized utility. The fact that $\bm V(\mu_2)$ is larger than $\bm V(\mu_1)$ in leximin order follows from two claims:\footnote{\cite{milchtaich2009weighted} gives a definition of leximin order directly in terms of statements similar to (i) and~(ii).}
\begin{enumerate}
\item[(i)] For every $v'<v$, the number of students having a normalized utility of $v'$ is the same at $\mu_2$ and at $\mu_1$.
\item[(ii)] The number of students having a normalized utility of $v$ is strictly smaller at $\mu_2$ than at $\mu_1$.
\end{enumerate}
Note that the swap affects only the utilities of students at $s_1$ and $s_2$ (this set of students, $I':=\mu^{-1}(s_1)\cup \mu^{-1}(s_2)$, is the same at $\mu_1$ and $\mu_2$).
We shall show that:  
\begin{itemize}
\item[(iii)] At $\mu_1$, all the normalized utilities of students in $I'$ are weakly above $v$ with some equal to $v$.
\item[(iv)] At $\mu_2$, all the normalized utilities of students in $I'$ are strictly above $v$.
\end{itemize} 
Given that the normalized utilities of students in $I\setminus I'$ are unchanged, both claims (i) and (ii) follow from (iii) and (iv).

We have $I'=\{i\}\cup\{j\}\cup I_1\cup I_2$ where $I_1=\mu^{-1}_1(s_1)\setminus \{i\}=\mu^{-1}_2(s_1)\setminus\{j\}$ and $I_2=\mu^{-1}_1(s_2)\setminus \{j\}=\mu^{-1}_2(s_2)\setminus\{i\}$. 
We will use the fact that at every matching, all students at the same school get the same normalized utility. 

To show (iii) and (iv), we consider 4 groups of agents in turn:
\begin{enumerate}
    \item (Student $i$.)  $V_i(\mu_2)>V_i(\mu_1)=v$ because $(i,s_2)$ is a blocking pair. 
    \item (Students in $I_1$.) For all $k\in I_1$, $V_k(\mu_2)>V_k(\mu_1)=V_i(\mu_1)=v$ because $w_i>w_j$. 
    \item (Students in $I_2$.) For all $k\in I_2$, $V_k(\mu_2)=V_i(\mu_2)>v$ where the inequality is by part 1. At the same time, $V_k(\mu_1)>V_k(\mu_2)>v$ where the first inequality is by $w_i>w_j$. 
    \item (Student $j$.) $V_j(\mu_2)=V_k(\mu_2)>v$ where $k\in I_1$ and the inequality follows from part~2. At the same time, $V_j(\mu_1)=V_k(\mu_1)>V_k(\mu_2)>v$ where $k\in I_2$. 
\end{enumerate}
Thus, for all $k\in I'$, $V_k(\mu_1)\geq v$, with $V_k(\mu_1)=v$ for $k\in \{i\}\cup I_1$, so (iii) holds. At the same time, for all $k\in I'$, $V_k(\mu_2)>v$, so (iv) holds. It follows that (i) and (ii) hold, so $\bm V(\mu_2)\succ^{leximin}\bm V(\mu_1)$, as desired.

Now return to the case where the blocking school is under capacity, and suppose $\mu_2$ is obtained from $\mu_1$ just by performing the block (sending $i$ to a vacant seat at $s$). Then the situation is easier to handle as there is no displaced student $j$. The above argument works with the following amendments: (a) consider only student $i$, the set $I_1$ the set $I_2$; (b) in the calculation of the utilities of students in $I_1$ and $I_2$ (cases 2 and 3), use the value $w_j=0$. All inequalities go through, and thus (i), (ii), (iii) and (iv) are established. So we also conclude that $\bm V(\mu_2)\succ^{leximin}\bm V(\mu_1)$, as desired.
 
All the conclusions then follow, as we discussed in the beginning of the proof.
\end{proof}

The property that any matching is connected to a stable one by a sequence of blocks is to some extent analogous to the classical \emph{finite improvement property} (FIP) from the potential games literature.\footnote{See \cite{monderer1996potential}, \cite{milchtaich1996congestion}, \cite{milchtaich2009weighted}.} The FIP says that any sequence of strategy profiles where each profile is obtained from the previous one by a profitable deviation of one player must be finite. Note, however, that a full analog to the FIP here would be the statement that starting from any matching, \emph{any} sequence of blocks leads to a stable matching. Proposition~\ref{leximin} does not establish quite this; it only asserts that there always exist \emph{certain} sequences of blocks that lead to stability, namely, the ones built from blocks with schools under capacity and block-associated swaps.
This corresponds to the existence of a \emph{weak better-reply potential} in the terminology of \cite{demuynck2024potentials}.

Now we turn to the question of justified envy.

First, as promised in section~\ref{sec: preliminaries}, we give two simple examples showing that the notions of stability and absence of justified envy are independent in our environment. The examples differ only in the amount of resources of one of the schools.
They also illustrate other important features of our setting.

The first example features a stable matching that admits justified envy. 
\begin{example}\label{example 1}
Suppose there are two schools, $A$ and $B$, with $R_A=1.5$, $R_B=1$, $q_A=q_B=2$ and two students, 1 and 2 with $w_1=1.01$, $w_2=1$, so both schools prefer student 1 to student 2. Consider a matching $\mu$ with $\mu(1)=B$, $\mu(2)=A$. It is stable since any moving student would take the second seat at a new school and get only (around) half of its resource. However, at $\mu$, student 1 justifiably envies student 2. 
\end{example}
Example~\ref{example 1} also demonstrates that, even though a stable matching always exists under weight-based resource allocation by Proposition~\ref{leximin}, there may not exist a \emph{student-optimal} stable matching. Indeed, in Example~\ref{example 1} there are two stable matchings---the ones that place one student at each school. However, each of the stable matchings is preferred to the other by the student placed at school A. A similar absence of a student-optimal stable matching in a setting with negative externalities has been observed in \cite{copland2023school} but not in \cite{phan2024crowding}. It has also been observed in matching with contracts when substitutability fails \citep{biro2022large, abizada2016stability}.

The second example features a matching which does not admit justified envy and yet is unstable. 

\begin{example}\label{example 2}
The example is the same as Example~\ref{example 1}, but now $R_A=3$. Consider a matching $\mu'$ with $\mu'(1)=A$, $\mu'(2)=B$. Student 1 does not envy student 2, and thus $\mu'$ admits no justified envy, but $\mu'$ is unstable, as $(2,A)$ is a blocking pair.
\end{example}
Example~\ref{example 2} also demonstrates that, as we noted in sections~\ref{sec: intro} and \ref{sec: preliminaries}, in our settings a core matching is not necessarily pairwise stable.\footnote{\label{stable_not_core} At the same time, a pairwise stable matching may not be in the core. For instance, in Example~\ref{example 1} the matching that places student 2 at A and student 1 at B is pairwise stable but not in the core, since both school A and student 1 would prefer to form the coalition $\{1,A\}$.} Indeed, the unstable matching $\mu'$ is, in fact, in the core (defined by weak domination): 
no group of students and a school can form a new coalition which every its member will weakly prefer to her coalition at $\mu'$ and some will strictly prefer.\footnote{Here, as there are only two students, the preferences of each school over coalitions are uniquely pinned down by responsiveness.} As we described in section~\ref{sec: preliminaries}, the reason for this unusual feature is the negative externalities. Under core stability, the block $(2,A)$ does not happen as student 1 does not approve it due to being negatively affected. In contrast, under pairwise stability, the approval of student 1 is not required for the block.

Despite Examples~\ref{example 1} and \ref{example 2}, we show that in this setting, there always exists a matching which is simultaneously stable and admitting no justified envy. In fact, any leximin-optimal matching $\mu^*$ is such. 

\begin{corollary}\label{no envy}
In the setting of weight-based resource allocation, described above, there exists a stable matching that admits no justified envy.
\end{corollary}

\begin{proof}
Similar to block-associated swaps, a situation in which $i$ has justified envy towards $j$ gives rise to a hypothetical \textbf{justified-envy-associated swap} in which one would place $i$ to $j$'s school and vice versa (for that, the justified envy does not have to be mutual, in fact, it cannot be due to the schools' preferences being the same). As the block-associated swap, the justified-envy-associated swap is merely a proof device; nothing in the definition of justified envy says that such a swap should happen. After any such swap, $\bm V(\mu)$ would grow in leximin order by the same argument as for block-associated swaps. Thus, any matching $\mu^*$ that maximizes $\bm V(\mu)$ in leximin order cannot admit any such swaps. Therefore, $\mu^*$ must be not only stable but also free of justified envy.
\end{proof}

The lack of justified envy at $\mu^*$ means that upon replacing any lower-weight student $j$ in any school, student $i$ would get a weakly smaller amount of resources, that is, 
\begin{equation}\label{no envy with resources}
u_{is}=\frac{w_iR_s}{\sum_{k\in\mu^{*-1}(s)}w_k}\geq \frac{w_i R_{s'}}{w_i-w_j+\sum_{k\in\mu^{*-1}(s')}w_k},   
\end{equation}
where $s=\mu^*(i)$, $s'=\mu^*(j)$. As the RHS of \eqref{no envy with resources} is increasing in $w_i$, this, in its turn, implies that it will decrease if we decrease $w_i$ to $w_j<w_i$, so 
\[u_{is}=\frac{w_iR_s}{\sum_{k\in\mu^{*-1}(s)}w_k}\geq \frac{w_i R_{s'}}{w_i-w_j+\sum_{k\in\mu^{*-1}(s')}w_k}\geq \frac{w_j R_{s'}}{\sum_{k\in\mu^{*-1}(s')}w_k}=u_{js'}.\]
Thus, at $\mu^*$, any higher-ranked student $i$ gets weakly more resources than any lower-ranked student $j$; this matching is meritocratic overall.

\subsection{A generalization}\label{generalization}
Clearly, Proposition~\ref{leximin} can be generalized. For example, the same argument works if
\begin{equation}\label{general_utility}
u_{is}=\frac{w_i}{\sum_{j\in\mu^{-1}(s)} w_j} f_s\left(\sum_{j\in\mu^{-1}(s)}w_i\right),    
\end{equation}
where $f_s(\cdot)$ are any increasing functions such that $f_s(x)/x$ is decreasing (e.g., they are concave with $f_s(0)=0)$. This corresponds to a setting where there is a joint ``production'' of educational output according to the production function $f_s(\cdot)$ at school $s$, and the produced output is divided in proportion to weights.

Even more generally, following the tradition of the matching literature, one may seek sufficient conditions on the agents' ordinal preference profile that guarantee the existence of a stable matching via the above argument. Upon an inspection of the proof, one sees that one has to assume that there exists a common order on $S\times 2^{I}$, consistent in a certain way with every agent's preferences. 

More precisely, let $>$ be a strict total order\footnote{A strict total order is a complete, transitive and asymmetric binary relation.} on $S\times 2^{I}$. We say that $>$ is \textbf{consistent with student $i$'s strict preferences} $\succ_i$ if for all coalitions $(s_1,I_1),(s_2,I_2)$ with $i\in I_1\cap I_2$,
\[
(s_1,I_1)\succ_i(s_2,I_2)\Rightarrow (s_1,I_1)>(s_2,I_2) .
\]

We say that $>$ is \textbf{reverse-consistent with the preferences of school $s$} if: 
\begin{enumerate}
\item For any set of students $I_0$ and any students $i,j\notin I_0$, 
\[i\succ_s j\Rightarrow (s,\{j\}\cup I_0)>(s,\{i\}\cup I_0).\]
\item For any set of students $I_0$ and student $i\notin I_0$, $(s,I_0)>(s,\{i\}\cup I_0)$.
\end{enumerate}

The existence of a total order $>$ consistent with every student's strict preferences implies that students' preferences are \emph{pairwise aligned} (up to indifferences), that is, for any coalitions  $(s_1,I_1),(s_2,I_2)$ with $i,j\in I_1\cap I_2$, $(s_1,I_1)\succ_i(s_2,I_2)\Rightarrow (s_1,I_1)\succeq_j(s_2,I_2)$.  However, as 
we will assume that the schools' preferences are \emph{reverse}-consistent with $>$,
the preferences profile of \emph{all} agents will  \emph{not} be pairwise aligned; in fact, the schools' preferences are \emph{counter}-aligned with those of students. This is another major difference from \cite{pycia2012stability} (the first being the different stability concept) where a key sufficient condition for (core) stability is that the profile of \emph{all agents'} preferences is pairwise aligned.\footnote{The precise condition in \cite{pycia2012stability} is that for any agents $a,b$ and any two proper coalitions $C$ and $C'$ containing $a$ and $b$, $C'\succeq_a C\iff C'\succeq_b C$.}

For example, for the weight-based resource allocation setting above, the order $>$ which is consistent with every student's preferences and reverse-consistent with every school's preferences would be the one that sorts elements of $S\times 2^I$ in the decreasing order of $R_s/\sum_{k\in I'} w_k$, with ties being broken arbitrarily.\footnote{\label{foot: non-distinct} In fact, Proposition~\ref{theorem} can accommodate the weight-based setting with possibly non-distinct weights satisfying $i\succ_s j\Rightarrow w_i\geq w_j$. For this, one can take an order $>$ that sorts 
elements of $S\times 2^I$ 
in the decreasing order of $R_s/\sum_{k\in I'} w_k$, with ties being broken not completely arbitrarily but in a way reverse-consistent with preferences of schools. That is, if $I'=\{i\}\cup I_0$, $I''=\{j\}\cup I_0$, and $i\succ_s j$, the order $>$ must satisfy $(s,\{j\}\cup I_0)>(s,\{i\}\cup I_0)$ even when $w_i=w_j$ and so $R_s/\sum_{k\in I''} w_k= R_s/\sum_{k\in I'} w_k$. It is always possible to find such an order: take any preference relation $P_s$ over sets of students responsive to $\succ_s$ and, whenever $R_s/\sum_{k\in I'} w_k= R_s/\sum_{k\in I''} w_k$ for some sets $I'$ and $I''$, define $(s,I'')>(s,I')$ iff $I'P_s I''$. Cross-school ties may be broken arbitrarily.
} One class of ties emerges when the set $I'$ is empty. Then, all of 
$R_s/\sum_{k\in I'} w_k$ numbers are infinitely large, and the order $>$ can rank them in any way (but higher than all other coalitions). Similarly, the relevant order $>$ for the general utility functions \eqref{general_utility} would be the one that sorts elements of $S\times 2^I$ 
in the decreasing order of $f_s\left(\sum_{k\in I'} w_k\right)/\sum_{k\in I'} w_k$.

\begin{proposition}\label{theorem}
Suppose there exists a strict total order $>$ on $S\times 2^{I}$ which is consistent with every student's strict preferences and reverse-consistent with every school's preferences. Suppose every student ranks the outside option the lowest and the schools' preferences over individual students are the same. Then, there exists a stable matching that admits no justified envy. Moreover, a stable matching can be reached from any matching by a sequence of blocks.
\end{proposition}

\begin{proof}
The algorithm is the same as in the proof of Proposition~\ref{leximin}. The Preparatory stage works correctly due to the assumptions on the outside option and common schools' preferences. 

Given $>$, define the function
$N: S \times 2^I \xrightarrow{} \mathbb{R}$ by
$N(X) := |\{Y \in S \times 2^I | X>Y\}|$.  $N(X)$ is a ``utility function'' representing the order $>$. 
For every student $i=1,\ldots,n$, let
\[V_i(\mu):=N((\mu(i),\mu^{-1}(\mu(i))))\mbox{ and }\bm{V}(\mu) := (V_1(\mu), V_2(\mu), \ldots, V_n(\mu)).\]

We shall show that after every step of the Main stage, $\bm V(\mu)$ will grow in leximin order, from which all the conclusions will follow.
To do that, we establish a number of inequalities that relate the values of $N(\cdot)$ at various coalitions existing before and after a block or a block-associated swap. 

Consider a block-associated swap in which student $i$ goes from $s_1$ to $s_2$ and student  $j$ goes from $s_2$ to $s_1$, changing the matching from $\mu_1$ to $\mu_2$.

As $(i,s_2)$ is a blocking pair, we have
$(s_2,\mu_2^{-1}(s_2))\succ_i(s_1,\mu_1^{-1}(s_1))$, so by consistency with students' preferences, $(s_2,\mu_2^{-1}(s_2))>(s_1,\mu_1^{-1}(s_1))$, and thus
    \begin{equation}\label{1}
N((s_1,\mu_1^{-1}(s_1)))<N((s_2,\mu_2^{-1}(s_2))).
    \end{equation}

Now, as $s_2$ has taken $i$ instead of $j$, $i\succ_{s_2} j$. By part 1 of the reverse-consistency with schools' preferences, $(s_2,\mu_1^{-1}(s_2))>(s_2,\mu_2^{-1}(s_2))$. 
Thus,
\begin{equation}\label{2}
    N((s_2,\mu_2^{-1}(s_2)))< N((s_2,\mu_1^{-1}(s_2))).
\end{equation}
Combining \eqref{1} and \eqref{2}, we get
\begin{equation}\label{3}
N((s_1,\mu_1^{-1}(s_1)))<N((s_2,\mu_1^{-1}(s_2))).
\end{equation}

Now consider school $s_1$. By the fact that all schools' preferences are the same, we have $i\succ_{s_1} j$. By part 1 of the reverse-consistency with schools' preferences, $(s_1,\mu_2^{-1}(s_1))>(s_1,\mu_1^{-1}(s_1))$ and thus,   
\begin{equation}\label{4}
 N((s_1,\mu_1^{-1}(s_1)))<N((s_1,\mu_2^{-1}(s_1))).  
\end{equation}

Finally, we show that $\bm{V}(\mu_2)\succ^{leximin}\bm{V}(\mu_1)$.
Let $v:=N((s_1 , \mu_1(s_1)))$. Let the sets $I'$, $I_1$, $I_2$ be as in the proof of Proposition~\ref{leximin}.
Then, it is sufficient to show analogs of statements (iii) and (iv) which will read as:
\begin{itemize}
\item[(iii')] For all $k\in I'$, $V_k(\mu_1)\geq v$ with equality for some $k\in I'$.
\item[(iv')] For all $k\in I'$, $V_k(\mu_2)>v$.
\end{itemize}
We again consider 4 groups of agents in turn:
\begin{enumerate}
\item (Student $i$.) We have $v=V_i(\mu_1)=N((s_1,\mu^{-1}_1(s_1)))<N((s_2, \mu^{-1}_2(s_2)))=V_i(\mu_2)$,  by \eqref{1}.
\item (Students in $I_1$.) For $k\in I_1$,  \[v=V_k(\mu_1)=N((s_1 , \mu^{-1}_1(s_1)))<N((s_1 , \mu^{-1}_2(s_1)))=V_k(\mu_2)\] by \eqref{4}.
\item (Students in $I_2$.) For $k\in I_2$, $V_k(\mu_1)=N((s_2, \mu^{-1}_1(s_2)))$, $V_k(\mu_2)=N((s_2, \mu^{-1}_2(s_2)))$. Both of these numbers are strictly larger than $v=N((s_1 , \mu^{-1}_1(s_1)))$ by \eqref{3} and \eqref{1}.
\item (Student $j$.) We have $V_j(\mu_1)=N((s_2, \mu^{-1}_1(s_2)))$ and  $V_j(\mu_2)=N((s_1, \mu^{-1}_2(s_1)))$. Both of these numbers are strictly larger than $v=N((s_1 , \mu^{-1}_1(s_1)))$ by \eqref{3} and \eqref{4}.
\end{enumerate}
It follows that $\bm{V}(\mu_2)\succ^{leximin}\bm{V}(\mu_1)$. 

As in Proposition~\ref{leximin}, the argument is even simpler for blocks not leading to a student being involuntarily released (blocks with a school under capacity). The inequality \eqref{1} still holds, as $(i,s_2)$ is a blocking pair; \eqref{2} and \eqref{4} now hold by part 2 of the reverse-consistency with schools' preferences. The set of affected agents $I'$ does not include the displaced student $j$, so 1.-3. above establish that $\bm{V}(\mu_2)\succ^{leximin}\bm{V}(\mu_1)$.

All the conclusions then follow as in Proposition~\ref{leximin} and Corollary~\ref{no envy}.
\end{proof}

\section{Rank-based resource allocation}\label{sec:rank}
Now we analyze the second setting where a stable matching is guaranteed to exist by a leximin-related argument---the setting of rank-based resource allocation. In fact, here the leximin argument will be intertwined with the classic deferred acceptance algorithm and will not involve any block-associated swaps. This setting is not covered by Proposition~\ref{theorem}, as in it a total order $>$ consistent with every student's preferences does not necessarily exist. This is because, as we will see below, even the students' preferences are not necessarily pairwise aligned.

Suppose each school bases its resource allocation on its preferences over \emph{enrolled} students but not on the student-specific weights. Namely, for every $s$ and every $k\in\{1,\ldots,q_s\}$ there are numbers $\alpha_r^s(k)$, $r=1,\ldots,k$ such that  $\alpha_r^s(k)> 0$, $\sum_{r=1}^k\alpha_r^s(k)=1$. 
These numbers represent the shares of a school's resource that students will get depending on their relative rank $r$ and the class size $k$. 
For example, a school with a capacity of 3 might divide its resource among the students according to the following rule:
\[
\begin{pmatrix}
\alpha_1(1) &  &  \\
\alpha_1(2) & \alpha_2(2) &  \\
\alpha_1(3) & \alpha_2(3) & \alpha_3(3)
\end{pmatrix}=
\begin{pmatrix}
1 &  &  \\
0.5 & 0.5 &  \\
0.4 & 0.35 & 0.25
\end{pmatrix}.
\]
That is, if there are 2 students enrolled, it 
divides the resource equally, but if there are 3 students, it gives 0.4 of the resource to the highest-ranked student among the 3, 0.35 to the one ranked second, and the rest to the lowest-ranked student. This proportion does not depend on the school's ranking of these students in the entire population: the students ranked 1, 3 and 5 in the population will divide the resource in the same proportion as the students ranked 2, 3 and 8.
So in general, at school $s$, student $i$ will get a utility of 
\begin{equation}\label{utility_rank}
u_{is}=R_s\cdot \alpha_{rank(i,\mu^{-1}(s)|s)}^s(|\mu^{-1}(s)|),  
\end{equation}
where $R_s>0$ is the total amount of resources at $s$, and  $rank(i,\mu^{-1}(s)|s)$ is the relative rank of $i$ in the set $\mu^{-1}(s)$ according to $\succ_s$ (that is, the number of students weakly preferred to $i$ by $s$ among the set of hired students). The students' preferences $\succeq_i$ are defined by \eqref{utility_rank}, with the utility of being unassigned being always equal to 0. Note that student with population rank 3 in the example above is indifferent between the two coalitions; indeed, the rank-based setting introduces some inherent indifferences into the students' preferences $\succeq_i$.

Here, the schools may have different preferences $\succ_s$, and even schools with the same preferences may employ different $\alpha^s_r(k)$ rules, subject to natural monotonicity requirements: (1) higher-ranked students get more than lower-ranked, i.e. for every $s$, $\alpha_r^s(k)$ is non-increasing in $r$; (2) the more students are hired, the less gets each of them, i.e. for every $s$, $\alpha_r^s(k)$ is non-increasing in $k$. Both conditions (1) and (2) contribute to the externalities being (weakly) negative: upon the arrival of a new student, the existing students may get less not only because there are more students, but also because some of the remaining students may fall in relative rank.

In section~\ref{sec: weighted}, we saw that 
under the weight-based resource allocation, the students' preference profile is pairwise aligned while all agents' preference profile is not. To see that in the rank-based setting, even the students' preference profile is not necessarily pairwise aligned, note that schools give more resources to higher-ranked students, but the rankings may differ across schools. Thus, among two coalitions $\{s_1,i,j\}$ and $\{s_2,i,j\}$, $i$ may prefer the first one, and $j$ may prefer the second one if $i\succ_{s_1} j$ and $j\succ_{s_2} i$. Also, unlike the weight-based case, here the students' preferences may be not pairwise aligned even if the schools rank the students in the same way, since the allocation rules may still be different. Suppose both schools $s_1$ and $s_2$ have a resource of 1, but $s_1$ gives 0.6 of the resource to the higher-ranked student, while $s_2$ gives only 0.5 of the resource to such a student. Then, if for both schools $i\succ j$, $i$ prefers the coalition $\{s_1,i,j\}$ while $j$ prefers the coalition $\{s_2,i,j\}$.

Now we establish the existence of a stable matching under the rank-based resource allocation. For this, we use a combination of the leximin argument with the student-proposing deferred acceptance (DA) algorithm, where students will apply to specific schools' seats. Of course, how much of the resource a certain seat provides depends on the set of students hired by a school. Our construction below circumvents this problem. 

\begin{proposition}\label{rank-based}
In the setting of rank-based resource allocation, described above, a stable matching exists.
\end{proposition} 

\begin{proof}
\underline{Step 1.}
We will first fix the number of students hired by every school. For every school $s\in S$, let the number of students at school $s$ be fixed at a certain level $n_s\leq q_s$ such that $\sum_{s\in S}n_s\leq |I|$. Let $\bm n=(n_1,n_2,\ldots ,n_{|S|})$ be such a feasible vector of student quantities, and let $\mathcal{N}$ the set of all feasible $\bm n$.

Fixing $\bm n$ pins down the set of seats to be occupied and the amounts of the resources that the seats at every school give. Let $\sigma_{rs}$ be the seat at school $s$ that is occupied by the student with relative rank $r=1,2,\ldots,n_s$. Given $\bm n$, this seat provides a utility of $\tilde{u}_{rs}:=R_s\alpha_r^s(n_s)$. 

For every $\bm n\in \mathcal{N}$, we run a student-proposing deferred acceptance algorithm where students propose to specific \emph{seats} (from the set of seats that are to be occupied given $\bm n$) while assuming that this seat will provide a utility of $\tilde{u}_{rs}$. Each student just maximizes her utility while the seats inherit their preferences from the schools, so the seat $\sigma_{rs}$'s preferences are $\succ_s$. Thus, in the first round every student will propose to the seat with the highest $\tilde{u}_{rs}$, in the second round all but one student (the one who was selected in the first round) will propose to the seat with the second-highest $\tilde{u}_{rs}$, and so on. If several seats within the same school have the same $\tilde{u}_{rs}$, we let the students propose first to a seat with a lower $r$; cross-school ties may be broken arbitrarily.

As $\alpha_r^s(\cdot)$ is non-increasing in $r$ and given the tie-breaking rule, every seat $\sigma_{rs}$ will be occupied by the student with relative rank $r$ (among those matched to the school). Thus, students' expectations of utility will end up being correct. 

Equivalently, we run a serial dictatorship of seats, where the seats sequentially choose students in the decreasing order of $\tilde{u}_{rs}$ (with ties being broken as described above). That is, first the seat with the highest $\tilde{u}_{rs}$ chooses itself a student, then the seat with the second-highest $\tilde{u}_{rs}$ chooses itself a student from the remaining set of students, and so on. 

In this way, for each $\bm n\in\mathcal{N}$ we construct a certain matching $\mu_{cand}(\bm n)$. We call 
it a \textbf{candidate matching}.
Overall, Step 1 produces $|\mathcal{N}|$ candidate matchings. Let $\mathcal{M}_{cand}$ be set of candidate matchings. Let $\bm U(\mu)$ be the vector of students' utilities at matching $\mu$.

\underline{Step 2.} Now consider (any) matching $\mu^*\in \mathcal{M}_{cand}$ that maximizes $\bm U(\mu)$ in the leximin order over $\mathcal{M}_{cand}$. We claim that $\mu^*$ is stable. 

Suppose, by way of contradiction, that there exists a blocking pair $(i,s)$. Consider two cases:
\begin{enumerate}
\item $|\mu^{*-1}(s)|=q_s$. Thus, as a result of the block, $i$ occupies at $s$ the seat $\sigma$ which used to be occupied by another student $j$, with $i\succ_s j$, who is displaced to a lower-resource seat or out of the school $s$ entirely. 
At the same time $i$ gets a higher utility at $\sigma$ than at his seat $\sigma'$ at $\mu(i)$. But this means that $i$ must have applied to $\sigma$ before $\sigma'$ and should have been taken by $\sigma$ instead of $j$. Contradiction.

\item $|\mu^{*-1}(s)|<q_s$. Let $\mu'$ be the matching formed upon blocking (transferring $i$ to $s$). Consider further two sub-cases. 
\begin{enumerate}
    \item $rank(i,\mu'^{-1}(s)|s)<|\mu'^{-1}(s)|$, i.e., the blocking student $i$ is not the least preferred by $s$ among the students of $s$ at $\mu'$. Upon blocking, $i$ shifts one position lower the student $j$ (with $i\succ_s j)$ whose relative rank $r'$ in $\mu^{*-1}(s)$ is the same as the relative rank of $i$ in $\mu'^{-1}(s)$. As $\alpha_{r}^s(k)$ is non-increasing in $k$, we have 
    \begin{equation*}\label{chain_u}
    U_j(\mu^*)=R_s\alpha_{r'}^s(|\mu^{*-1}(s)|)\geq R_s\alpha_{r'}^s(|\mu^{*-1}(s)|+1)= U_i(\mu').    
    \end{equation*}
    Also, $U_i(\mu')>U_i(\mu^*)$, as $(i,s)$ is a blocking pair. Thus, 
    \begin{equation*}
    U_j(\mu^*)\geq U_i(\mu')>U_i(\mu^*).    
    \end{equation*}
Hence, the seat $\sigma$ of $j$ gave more resources to $j$ at $\mu^*$ than seat $\sigma'$ gave to $i$ at $\mu^*$. But this again means that $i$ must have applied to $\sigma$ before $\sigma'$ and should have been taken by $\sigma$ instead of $j$. Contradiction.
     
\item $rank(i,\mu'^{-1}(s)|s)=|\mu'^{-1}(s)|$, i.e., the blocking student $i$ is the least preferred by $s$ among the students of $s$ at $\mu'$. Then, all students who became worse-off after $i$ joined $s$---these are the students previously enrolled at $s$---have utilities that are greater than the new utility of $i$ by the fact that $\alpha^s_r(k)$ is non-increasing in $r$. Thus, $\bm U(\mu')\succ^{leximin}\bm U(\mu^*)$. (Defining $v:=U_i(\mu^*)$ we again get analogs of statements (iii) and (iv) from section~\ref{sec: weighted}.)

Now, let $\bm n (\mu')$ be the student quantity profile of $\mu'$. Let $\mu''\in \mathcal{M}_{cand}$ be the candidate matching with the same student quantity profile, i.e. $\bm n (\mu'')=\bm n(\mu')$. As every seat provides the same amount of resources at $\mu''$ and at $\mu'$, we have $\bm U(\mu'')\sim^{leximin} \bm U(\mu')$. Thus, 
\[\bm U(\mu'')\sim^{leximin} \bm U(\mu')\succ^{leximin}\bm U(\mu^*).\]

As $\mu''\in\mathcal{M}_{cand}$, it follows that $\mu^*$ does not maximize $\bm U(\mu)$ in the leximin order over $\mathcal{M}_{cand}$. Contradiction.

\end{enumerate}   
\end{enumerate}
\end{proof}
In Appendix~\ref{app: example prop 3}, we illustrate the construction of $\mu^*$ in the proof of Proposition~\ref{rank-based} by means of an example.

From the same argument as in Case 1 in the proof of Proposition~\ref{rank-based}, it follows that \emph{all} matchings in $\mathcal{M}_{cand}$ do not admit justified envy. Thus, the stable matching $\mu^*\in \mathcal{M}_{cand}$ does not admit it either. Hence, as in the weight-based case, we get the following corollary.  
\begin{corollary}\label{no envy 2}
In the setting of rank-based resource allocation, described above, there exists a stable matching that admits no justified envy.
\end{corollary}

Three additional remarks are in order.
\begin{enumerate}
\item Since all possible multisets of utilities appear under candidate matchings, $\mu^*$ also maximizes $\bm U(\mu)$ in leximin order globally. However, unlike the weight-based case, it is not true that \emph{every} matching that maximizes $\bm U(\mu)$ in leximin order globally, is stable. For stability, we have to select a matching from $\mathcal{M}_{cand}$. 

\item Whereas in the weight-based setting of section~\ref{sec: weighted} a stable matching $\mu^*$ maximized in the leximin order the vector of students' \emph{normalized} utilities $\bm V$, in the rank-based setting the stable matching $\mu^*$ maximizes in the leximin order the vector of students' \emph{non-normalized} utilities $\bm U$. 
 
\item Examples~\ref{example 1} and \ref{example 2} can be easily replicated in the rank-based setting (just assume that any school divides its resource equally among its students). Thus, the conclusions that there may not exist a student-optimal stable matching and that a core matching is not necessarily pairwise stable extend to the rank-based setting as well.

\end{enumerate}

\subsection{A generalization}\label{sec: rank-gen}
As in the weight-based setting of section~\ref{sec: weighted}, the result for the rank-based setting (Proposition~\ref{rank-based}) can be generalized beyond the case of pure resource allocation. 

We say that the preferences of student $i$ over coalitions $(s, \tilde{I})$ \textbf{depend only on school, number of students, and $i$'s relative rank in his class} if there exists a preference relation $\succeq_i'$ over (a relevant subset of) $S\times \mathbb{N}\times \mathbb{N}$ such that for any two coalitions $(s_1,I_1)$, $(s_2,I_2)$, where $I_1, I_2 \in 2^I_i$,
\[(s_1,I_1)\succeq_i (s_2,I_2) \iff (s_1,|I_1|,rank(i,I_1|s_1))\succeq_i' (s_2,|I_2|,rank(i,I_2|s_2)).\]
We say that the preferences of student $i$ are \textbf{weakly decreasing in the number of students} if for all $s$, $n$ and $r\leq n$, 
\[(s,n,r)\succeq_i' (s,n+1,r).\]
We say that the preferences of student $i$ are \textbf{weakly decreasing in rank} if for all $s$, $n$ and~$r<n$, 
\[(s,n,r)\succeq_i' (s,n,r+1).\]

\begin{proposition}\label{rank_gen}
Suppose the preferences of every student over coalitions depend only on school, number of students, and $i$'s relative rank in his class, being weakly decreasing in the number of students and rank. Suppose every student ranks the outside option the lowest and the preferences $\succeq_i'$ over $(s,n,r)$ are the same for all students $i$. Then, there exists a stable matching that admits no justified envy. 
\end{proposition}

For example, Proposition~\ref{rank_gen} allows to generalize Proposition~\ref{rank-based} to the setting where the utility of a student $i$ at school $s$ is given by 
\[u_{is}=K_s+ R_s\alpha^s_r(n_s),\]
where $r=rank(i,\mu^{-1}(s)|s)$ and $n_s=|\mu^{-1}(s)|$, so the second addend represents, as before, the amount of resources a student receives depending on her rank. The new first addend is the non-rival component of utility that a school provides, such as the brand value of a school. 

The proof of Proposition~\ref{rank_gen} is essentially the same as that of Proposition~\ref{rank-based}, so we omit it.  For it, as the relevant utility function one takes any common utility function $U(s,n,r)$ representing the preferences $\succeq'_i$. Using $U(s,n,r)$, one can ascribe utilities to specific seats for every $\bm n\in \mathcal{N}$ and then use the same construction as in Proposition~\ref{rank-based}.

As we have seen above, in the rank-based setting even the students' preferences over coalitions need not be pairwise aligned. However, Propositions \ref{rank-based} and \ref{rank_gen} still assume a great deal of correlation in the students' preferences: the derived students' preferences over $(s,n,r)$ are aligned. Thus, qualitatively, the driving force behind the stability here and in \cite{pycia2012stability} is largely the same, even though the stability concepts and the precise sense of alignment are different.

\section{Non-existence of a stable matching: an example}
\label{sec: counterexample}
Now we provide an example with no stable matching, serving as a counterpoint to the positive results above. In this example, resource allocation is weight-based, but the weights are school-specific.
Proposition~\ref{theorem} is not applicable, as in this example a single order $>$ consistent with the preferences of both students 1 and 2 does not exist because the preferences are not pairwise aligned. Proposition~\ref{rank_gen}, in turn, is not applicable because the preferences of students over coalitions do not depend only on school, number of students, and rank.

After describing the blocks, we show which of them would not occur under school-independent weights and in the ``closest'' example with rank-based resource allocation, thus connecting the two settings.  

Let there be two schools, $A$ and $B$, with
\[
R_A=\frac45,\quad q_A=100,\qquad R_B=1,\quad q_B=2.
\]
There are two distinguished students, 1 and 2, whose weights at schools A and B are
\[
(w_1^A,w_2^A)=(200,50),\qquad (w_1^B,w_2^B)=(100,80),
\]
and $60$ additional students $i=3,\ldots,62$ with $w_{i}^A=w_{i}^B=1$.
The weights at each school reflect its preferences, so both schools prefer student 1 to student 2 to all other students, who may be ranked arbitrarily.

We will show that no stable matching exists in this example. 

First, any matching in which some student is not assigned to a school is not stable. Second, at any stable matching students $1$ and $2$ cannot be both at $A$: if 1 and 2 are in $\mu^{-1}(A)$ along with $z\in\{58, 59, 60\}$ unit-weight students, student 1 gets 
\[
u_1(A)=\frac{200}{50+200+z}\cdot \frac{4}{5}\leq \frac{16}{25},
\]
whereas, upon blocking with $B$, student 1 gets
\[
u_1(B)\ge\frac{100}{101}>\frac{16}{25}.
\]
Hence, such a matching is not stable.

Since $q_B=2$, and at least one of the students 1, 2 is at $B$, it remains to consider 5 possible compositions of $\mu^{-1}(B)$.

\begin{enumerate}
    \item  $\mu^{-1}(B)=\{1,2\}$. Then
\[
u_1(B)=\frac59, \qquad u_2(B)=\frac49. 
\]
If student $1$ blocks with $A$, he gets
\[
u_1(A)=\frac{200}{200+60}\cdot \frac{4}{5}=\frac{8}{13}>\frac59.
\]
\item $\mu^{-1}(B)=\{2\}$. A unit-weight student $i$ in $A$ gets
\[
\frac{1}{260}\cdot\frac{4}{5}=\frac{2}{650},
\]
while blocking with (taking a vacant seat at) $B$ yields
\[
\frac{1}{81}>\frac{2}{650}.
\]
\item $\mu^{-1}(B)=\{2,i\}$ for some unit-weight student $i$. Then, student 1 is at A and gets
\[
u_1=\frac{200}{200+59}\cdot\frac{4}{5}=\frac{160}{259}.
\]
If student $1$ blocks with $B$, he eliminates student $2$ from $B$ and gets
\[
\frac{100}{101}>\frac{160}{259}.
\]
\item $\mu^{-1}(B)=\{1,i\}$ for some unit-weight student $i$. Then, student 2 is at A and gets
\[
u_2=\frac{50}{50+59}\cdot\frac{4}{5}=\frac{40}{109}.
\]
If student $2$ blocks with $B$, he gets
\[
\frac{80}{100+80}=\frac{4}{9}>\frac{40}{109}.
\]
(After this block, we get to $\mu^{-1}(B)=\{1,2\}$, so blocks 1-4 form a cycle.)
\item $\mu^{-1}(B)=\{1\}$. Then, student 2 at $A$ gets even less than $40/109$ while, upon blocking with $B$, he gets 4/9, as in case 4 above. 
\end{enumerate}

Had both schools' capacities been large (non-binding), the existence of a stable matching would be guaranteed by Theorem 3 from \cite{gusev2024existence}, which covers the case of two schools with arbitrary school-specific weights. Namely, one may check that in this case, a matching where student 1 is at $A$ and all other students are at $B$ would be stable.

Thus, adding the capacities changes the problem qualitatively. It is then perhaps more remarkable that, with school-independent weights, a stable matching exists under any capacities by Proposition~\ref{leximin}.\footnote{Technically, Proposition~\ref{leximin} only covers the case of distinct weights, but the non-distinct weights are covered by Proposition~\ref{theorem}, as described in footnote \ref{foot: non-distinct}.} One may check that if both schools used, say, school $B$'s weights $w_1=100$, $w_2=80$, $w_{i}=1$, for $i=3,\ldots, 62$, any matching where the students $\{1,i\}$ ($i\geq 3$) are at $B$ and the rest are at $A$ would be stable. The block that would not happen is the block 4: student 2 would not go to $B$ if student 1 is present there, since his weight at $A$ is now 80 instead of 50 and thus his utility at $A$ is higher. A similar effect occurs if we change the resource allocation rule in this example to the ``closest" rank-based one. Namely, suppose both schools rank the students as $1\succ 2\succ i$ for all $i\geq 3$ (the preferences over students $i\geq 3$ may be arbitrary), school $A$ divides is resource in the rank-based proportion $200:50:1:\ldots:1$ while school $B$ divides its resource in the rank-based proportion $100:80$. Then, block 4 would also not happen, since, without student 1, student 2 would have a relative rank of 1 at school $A$ and thus get an amount of 
\[\frac{4}{5}\frac{200}{200+50+58}\approx 0.5177,\]
which is higher than he would get at $B$ after block 4 ($4/9$). In this rank-based setting, a stable matching is guaranteed to exist by Proposition~\ref{rank-based}, and one may check that any matching where $\{1,i\}$ ($i\geq 3$) are at school $B$ (with the rest at $A$) is indeed stable.

In the weight-based setting with school-independent weights (section~\ref{sec: weighted}), the resource allocation does not depend on school but depends strongly on individual. In the rank-based setting (section~\ref{sec:rank}), the resource allocation may depend on school but does not depend strongly on individual---it only depends on her relative rank in a school. 
Thus, our results indicate if the resource allocation does not depend on school (Proposition~\ref{leximin}) or does not depend too much on the individual (Proposition~\ref{rank-based}), we get stability. But, as the above example shows, when the resource allocation depends both on school and strongly on individual, stability may be lost.

\section{Conclusion}\label{sec: conclusion}
In this paper, we approached matching with negative externalities from the perspective of congestion games. In two classes of environments motivated by school choice with resource allocation, this yielded novel existence results achieved by suitable adaptations of the leximin technique from the congestion games literature.

The first class of environments is closer to existing studies of congestion games. It generalizes the setting of weight-based resource allocation in which the known leximin argument already establishes existence if the schools' capacities are not binding (and so we have a well-understood instance of a congestion game). To deal with binding capacities and, as a consequence, involuntarily released students, we introduce a new technique of \emph{block-associated swaps} that can restore the leximin ordering and yield not only an existence result but also build a \emph{path to stability} from any matching. A similar concept of a \emph{justified-envy-associated swap} helps establish that the leximin-optimal matching is not only stable but is also free of justified envy, which, in our setting, are two different concepts due to the externalities. 

The second class of environments is more novel. It involves rank-based, rather than weight-based, resource allocation (and, more generally, rank-dependent students' utilities). Without binding capacities, this setting appears to be a novel type of congestion game. With or without binding capacities, we establish the existence of a stable matching admitting no justified envy by merging the leximin argument with the deferred acceptance algorithm. The proof technique here is substantially different from the one we use for the first class of environments.

Qualitatively, our results suggest three things. First, a certain alignment in preferences can sometimes compensate for failure of known individual-based sufficient conditions for existence of a pairwise stable matching (such as monotone externalities from \cite{pycia2021matching}). 
Second, with a fixed resource allocation rule, stability may be jeopardized when this rule is too sensitive to the coalition in question, while more rigid rules are conducive to stability. Finally, with potentially binding capacities stability may be harder to achieve than without them.

We hope that similar intersections between different fields will be found in future, facilitating progress and yielding new insights. Regarding the connection of matching with externalities and congestion games specifically, one may note that some results in the theory of congestion games do not, in fact, require negative externalities \citep{rosenthal1973class, konishi1997pure, kukushkin2007congestion}. That is, one may allow positive peer effects as opposed to congestion. Thus, it may be fruitful to explore the connection of the two fields further given the prominence of positive peer effects both in reality and in the literature on matching with externalities. 

\appendix
\section{Appendix}
\label{Appendix}

\subsection{Construction in Proposition 3: an example}
\label{app: example prop 3}

Suppose there are 2 schools (A and B) and 3 students (1, 2, and 3). Suppose the preferences of schools are as follows:
$1 \succ_A 2 \succ_A 3$, $\quad2 \succ_B 3 \succ_B 1$. The capacities of the schools are $q_A=q_B=2$. School A provides 2 units of the resource ($R_A=2$) while school B provides 1 unit $(R_B=1)$. When there are 2 students at a school, school A gives 0.75 of the resource to the student it ranks higher, while school B gives 0.51 of the resource to the student it ranks higher. Formally, $\alpha^A_1(2)=0.75$, $\alpha^B_1(2)=0.51$. Thus, school B is less resourceful but more equitable. We also automatically have $\alpha^A_2(2)=0.25$, $\alpha^B_2(2)=0.49$, $\alpha_1^A(1)=\alpha_1^B(1)=1$.

Here, each of the two schools has 3 possible student quantities (0, 1, and 2), but we cannot place 2 students at every school, as there are 3 students overall. Thus, there are $3\cdot 3-1=8$ student quantity profiles $\bm n$, $|\mathcal{N}|=8$, and there will be 8 candidate matchings.\footnote{Overall, there are $3^3-2=25$ possible matchings in this example, as every student can be placed 3 ways (in $A$, $B$ or to the no-school option), but we cannot put all students in $A$ or all students in $B$.}

The candidate matchings are described in the following table ($n_0$ denotes the number of students not assigned to any school).

\begin{table}[htbp]
\centering
\begin{tabular}{|c|c|c|}
\hline
$\bm n = (n_A,n_B,n_{0})$ & Candidate matching $\mu_{cand}(\bm n)$ & $\bm U=(U_1,U_2,U_3)$ \\
\hline
$(0, 0, 3)$ & $A - \{\}, B - \{\}$ & $ (0, 0, 0)$ \\
\hline
$(0, 1, 2)$ & $A - \{\}, B - \{2\}$ & $(0, 1, 0)$ \\
\hline
$(0, 2, 1)$ & $A - \{\}, B - \{2, 3\}$ & $(0, 0.51, 0.49)$ \\
\hline
$(1, 0, 2)$ & $A - \{1\}, B - \{\}$ & $(2, 0, 0)$ \\
\hline
$(2, 0, 1)$ & $A - \{1, 2\}, B - \{\}$ & $(1.5, 0.5, 0)$ \\
\hline
$(1, 1, 1)$ & $A - \{1\}, B - \{2\}$ & $(2, 1, 0)$ \\
\hline
$(1, 2, 0)$ & $A - \{1\}, B - \{2, 3\}$ & $(2, 0.51, 0.49)$ \\
\hline
$(2, 1, 0)$ & $A - \{1, 3\}, B - \{2\}$ & $(1.5, 1, 0.5)$ \\
\hline
\end{tabular}
\caption{The set of candidate matchings $\mathcal{M}_{cand}$ in this example.}
\label{tab:data}
\end{table}

For example, the candidate matching $\mu_{cand}(2,1,0)$ is obtained as follows. The quantity profile $(2,1,0)$ determines the utilities that the seats at each school provide: the two occupied seats at $A$ will provide the utilities $2\cdot 0.75=1.5$ and $2\cdot 0.25=0.5$, the one occupied seat at $B$ will provide a utility of 1. These three seats are then endowed with their respective schools' preferences over students, and one runs a student-proposing DA algorithm, which will be equivalent here to a serial dictatorship of seats (arranged in decreasing order of the utility they provide). First, the 1.5-seat picks its most-preferred student 1, the 1-seat then picks student 2, and lastly, the 0.5-seat takes student 3. The other candidate matchings are obtained similarly. 

Among the listed vectors $\bm U$, the vector $(1.5, 1, 0.5)$ is maximal in the leximin order as it uniquely maximizes the minimal utility. Thus, the matching that the proof of Proposition~\ref{rank-based} will output is $\mu^*=\mu_{cand}(2,1,0)$, i.e., $A - \{1, 3\}, B - \{2\}$. It is indeed stable: student 2, who can replace student 3 at $A$, does not want to do it, as $1>0.5$; students 1 and 3, who can join 2 at school $B$, do not want to do it either, as $1>0.49$, $0.5>0.49$. It is also free of justified envy (as all matchings in $\mathcal{M}_{cand}$): the envy towards student 1 is unjustified, and the envy of student 3 towards student 2 is not justified either.

\subsection{Monotone externalities condition does not hold in our setting}
\label{app: no me}
Unlike core stability  \citep{echenique2007solution, pycia2012stability}, our pairwise stability is indeed a special case of pairwise stability in \cite{pycia2021matching}. However, the monotone externalities condition, which is a key part of sufficient conditions for the existence of a stable matching in \cite{pycia2021matching}, typically fails in our environments. Roughly speaking, this condition says that any agent becomes weakly more selective (rejects weakly more contracts by inclusion) whenever the market conditions improve 
for agents on the same side. In our case, this would mean that any student becomes weakly more selective when another student improves her position by joining a school. However, this is indeed not the case: when a student $i$ joins a school $s$, he may make a current student $j$ at $s$ worse-off, so $j$ may then switch to another school $s'$ he previously rejected.

Here is a formal example using the machinery of \cite{pycia2021matching}. Suppose there are two students, $i_1$ and $i_2$, and two schools, $s_1$ and $s_2$. A contract is a school-student combination
so the set of all possible contracts is $X=\{x_1,x_2,x_3,x_4\}$ where $x_1=(s_1,i_1)$, $x_2=(s_2,i_1)$, $x_3=(s_1, i_2)$, and $x_4= (s_2,i_2)$. 

Suppose the resource allocation is weight-based and 
\begin{equation}\label{resource_ineq}
R_{s_1}>R_{s_2}>\frac{w_{i_2}R_{s_1}}{w_{i_1}+w_{i_2}}.  
\end{equation}
Note that student $i_1$ prefers to be at school $s_1$ rather than alone, so $\{x_1\}\succsim^I \emptyset$ where $\succsim^I$ is the minimal consistent pre-order for the student side.\footnote{Roughly speaking, the minimal consistent pre-order for a side $\theta$ is a minimal pre-order on the set of matchings that reflects better market conditions for side $\theta$, see the formal definition in \cite{pycia2021matching}.} However, it follows from \eqref{resource_ineq} that the choices of student $i_2$ from the set of contracts $\{x_3,x_4\}$ satisfy 
\[c_{i_2}(\{x_3,x_4\}|\emptyset)=\{x_3\},\quad c_{i_2}(\{x_3,x_4\}|\{x_1\})=\{x_4\},\]
and thus, the sets of rejected contracts are 
\[r_{i_2}(\{x_3,x_4\}|\emptyset)=\{x_4\},\quad r_{i_2}(\{x_3,x_4\}|\{x_1\})=\{x_3\}.\]
We have $r_{i_2}(\{x_3,x_4\}|\emptyset)\not\subseteq r_{i_2}(\{x_3,x_4\}|\{x_1\})$, so the monotone externalities condition does not hold. Clearly, 
a similar pattern (induced by an analog of \eqref{resource_ineq}) may hold in the rank-based setting as well.
Thus, one cannot invoke Theorem 1 from \cite{pycia2021matching} to establish the existence of a stable matching in our environments.

\subsection{Algorithm from \cite{gusev2024existence} may fail in our setting}
\label{app: gusev}
Suppose there are 2 schools ($A$ and $B$) and 4 students with the weights $w_1=10$, $w_2=9$, $w_3=8$, $w_4=7$, so every school's preferences are $1\succ 2\succ 3\succ 4$.
Suppose $R_A=1$, $R_B=0.6$. Every school's capacity is $q_s=2$.

The algorithm from Theorem 1 of \cite{gusev2024existence} is effectively a serial dictatorship of students. The algorithm lets
students choose schools greedily in order of their rank (from highest-ranked to lowest-ranked student). In \cite{gusev2024existence}, this algorithm is proven to terminate at a stable matching when capacities are not binding.

In this example with binding capacities, it will lead to the matching $\mu^{-1}(A)=\{1,3\}$, $\mu^{-1}(B)=\{2,4\}$, but it is not stable since $(2,A)$ is a blocking pair. Yet, a stable matching exists, namely $\mu^{*-1}(A)=\{1,2\}$, $\mu^{*-1}(B)=\{3,4\}$. This matching $\mu^*$ is precisely the one maximizing the vector of normalized utilities $\bm V(\mu)$ in leximin order since the lowest element of $\bm V(\mu^*)$, $0.6/(8+7)$, cannot be increased. The matching $\mu^*$ will be reached by our algorithm from section~\ref{sec: weighted} starting from any matching $\mu_0$.

\subsection{Algorithm from \cite{copland2023school} may fail in our setting}
\label{app: copland}
Suppose there are 3 schools (A, B, and C) and 5 students. The resources are $(R_A, R_B, R_C)=(1, 0.8, 0.51)$, the weights are $w_1=w_2=w_3=10$, $w_4=w_5=1$, and the capacities are $(q_A,q_B,q_C)=(2,1,2)$. The preferences of the schools are the same: $1 \succ 2 \succ 3 \succ 4 \succ 5$. As we show below, the \emph{Deferred Acceptance with Voluntary Withdrawals} (DAwVW) algorithm from \cite{copland2023school} terminates at the matching $\mu^{-1}(A)=\{1,3\}$, $\mu^{-1}(B)=\{2\}$, $\mu^{-1}(C)=\{4,5\}$, but it is not stable as $(1,B)$ is a blocking pair. Yet, a stable matching exists, namely $\mu^{*-1}(A)=\{2,3\}$, $\mu^{*-1}(B)=\{1\}$, $\mu^{*-1}(C)=\{4,5\}$, and it is found by our algorithm from section~\ref{sec: weighted} (Proposition~\ref{theorem} covers the case of equal weights per footnote~\ref{foot: non-distinct}.)

The DAwVW algorithm arbitrarily orders students and lets the students ``enter'' one by one in this order. At round $t$, student $i_t$ applies to the best school for him given the current situation (let it be school $s$). Three cases may arise. Case (i): If there is a vacant seat at $s$, $i_t$ takes it, but this may then trigger a voluntary withdrawal of some student $j$ from this school. Case (ii): If $s$ is at capacity but there is some student $j$ which $s$ prefers to $i_t$, $s$ takes $i_t$ and releases $j$. Case (iii): Otherwise, $i_t$ applies to his next preferred school given the situation.  
In cases (i) and (ii), the student $j$ (regardless of whether he withdrew voluntarily or was released involuntarily) then applies to the best school for him given the situation, playing the role of $i_t$, and the process repeats. When no more moves happen, round $t$ ends, and a new student $i_{t+1}$ enters the system to start round $t+1$. Under the assumption that the students' preferences over coalitions depend only on school and class size, \cite{copland2023school} shows that each round terminates, and the resulting matching is stable.
As we noted in footnote \ref{foot: copland milchtaich}, this argument appears to be related to the one in \cite{milchtaich1996congestion}.

In this example, this algorithm would proceed as follows.

\textbf{Round 0.}
We need to arbitrarily order all students. Let us take the order defined by the schools' preferences.

\textbf{Round 1.}
Place the student $1$ in his best available option---$A$. The school accepts him, and we go to the next round.

\textbf{Round 2.}
Place the student $2$ in his best available option---$B$. The school accepts him, and we go to the next round.

\textbf{Round 3.}
Place the student $3$ in his best available option---$C$. The school accepts him, and we go to the next round.

\textbf{Round 4.} 

\underline{Step 1.}
Place the student $4$ in his best available option---$A$. The school accepts him. As there is someone else in $A$ go to the next step.

\underline{Step 2.} We need to check if student $1$ wants to voluntarily withdraw. This is not the case, end round 4.

\textbf{Round 5.} 

\underline{Step 1}.
Place the student $5$ in his best available option---$C$. The school accepts him.

\underline{Step 2}. Student $3$ wants to voluntarily withdraw to his best available option---$A$. As he is better for $A$ the school accepts him and removes student $4$.

\underline{Step 3}. As there is an unmatched student, we go to an application step. Student $4$ goes to his best available option---$C$.

\underline{Step 4}. Student $5$ could not voluntarily withdraw anywhere, end round 5.

As there are no unmatched students, the algorithm terminates. However, it is easy to check that $(1, B)$ is a block, so the resulting matching is not stable.

The part of the proof in \cite{copland2023school} that does not hold in our setting is Observation~1. Although round $t$ terminates, it is not necessarily true that all students are held by their best feasible option. This is because here the composition of the class matters for a student, not only the class size.

\bibliographystyle{te}
\bibliography{bibliography}

\end{document}